\documentclass[11pt,letterpaper]{article}
\usepackage[T1]{fontenc}
\usepackage{lmodern}
\usepackage[hmargin=1in,vmargin=0.88in]{geometry}
\usepackage{amsmath,amssymb}
\usepackage{graphicx}
\usepackage{needspace}
\usepackage{booktabs,multirow}
\usepackage[font=small,labelfont=bf]{caption}
\usepackage{microtype}
\usepackage[authoryear,round]{natbib}
\usepackage{xurl}
\usepackage{xcolor}
\definecolor{linkblue}{HTML}{194F75}
\usepackage[colorlinks=true,allcolors=linkblue]{hyperref}
\hypersetup{
  pdftitle={pvDiT: A Plasma-Guided Vertex-Level Diffusion Transformer for Longitudinal Tau PET Synthesis},
  pdfauthor={Teng Zhang, Boxiao Yu, Wei Shao, Yi Su, Kuang Gong, for the Alzheimer's Disease Neuroimaging Initiative},
  pdfkeywords={Alzheimer's disease, Tau PET, Plasma, Diffusion transformer, Cortical surface, Longitudinal prediction}
}
\newcommand{\doi}[1]{\href{https://doi.org/#1}{doi:\nolinkurl{#1}}}
\title{\bfseries pvDiT: A Plasma-Guided Vertex-Level Diffusion\\
  Transformer for Longitudinal Tau PET Synthesis}
\author{%
  Teng Zhang$^{1}$, Boxiao Yu$^{2}$, Wei Shao$^{3}$, Yi Su$^{4}$, and Kuang Gong$^{2,*}$\\[2pt]
  \normalsize for the Alzheimer's Disease Neuroimaging Initiative\\[9pt]
  \parbox{0.99\textwidth}{\centering\small
    $^{1}$\,Department of Electrical and Computer Engineering, University of Florida, Gainesville, FL 32611, USA\\
    $^{2}$\,J. Crayton Pruitt Family Department of Biomedical Engineering,\\
    University of Florida, Gainesville, FL 32611, USA\\
    $^{3}$\,Department of Medicine, University of Florida, Gainesville, FL 32611, USA\\
    $^{4}$\,Banner Alzheimer's Institute, Phoenix, AZ 85006, USA\\[6pt]
    $^{*}$\,Corresponding author: \href{mailto:kgong@bme.ufl.edu}{\nolinkurl{kgong@bme.ufl.edu}}
    \quad \href{https://orcid.org/0000-0002-2669-2610}{ORCID: 0000-0002-2669-2610}%
  }%
}
\date{}

\begin{document}
\begingroup
  \setlength{\tabcolsep}{0pt}
  \maketitle
\endgroup

\begin{abstract}
\noindent
Longitudinal tau positron emission tomography (PET) enables the assessment of regional changes in tau burden in Alzheimer's disease. However, repeated PET scans are costly and expose participants to additional ionizing radiation. In this work, we investigated whether baseline tau PET images and longitudinal measures of plasma phosphorylated tau at threonine 217 (p-tau217) could be used to synthesize follow-up cortical tau PET maps.
We developed a plasma-guided vertex-level diffusion Transformer (pvDiT) that operates directly on cortical surface vertices. The model is conditioned on the baseline tau PET surface, plasma p-tau217 concentrations at baseline and follow-up, and the time interval between PET scans.  A self-attention mechanism is employed to capture long-range spatial dependencies across cortical regions. The study included 210 longitudinal tau PET scan pairs from 113 participants in the Alzheimer's Disease Neuroimaging Initiative (ADNI).
For the whole-cortex mean standardized uptake value ratio (SUVR), pvDiT achieved a normalized root-mean-square error (NRMSE) of 0.118 on the test set, compared with 0.138 for Transformer-based regression and 0.124 for linear regression. It also achieved the lowest error in all five cortical regions evaluated and the highest structural similarity in four.  Greater increases in plasma p-tau217 concentrations were associated with greater predicted cortical tau accumulation.
The proposed framework demonstrates the potential of integrating longitudinal plasma p-tau217 measurements with baseline tau PET imaging to estimate regional changes in cortical tau burden and augment research datasets when follow-up tau PET scans are unavailable.

\end{abstract}

\section{Introduction}
\label{sec:introduction}

\begin{figure}[t]
  \centering
  \includegraphics[width=\linewidth]{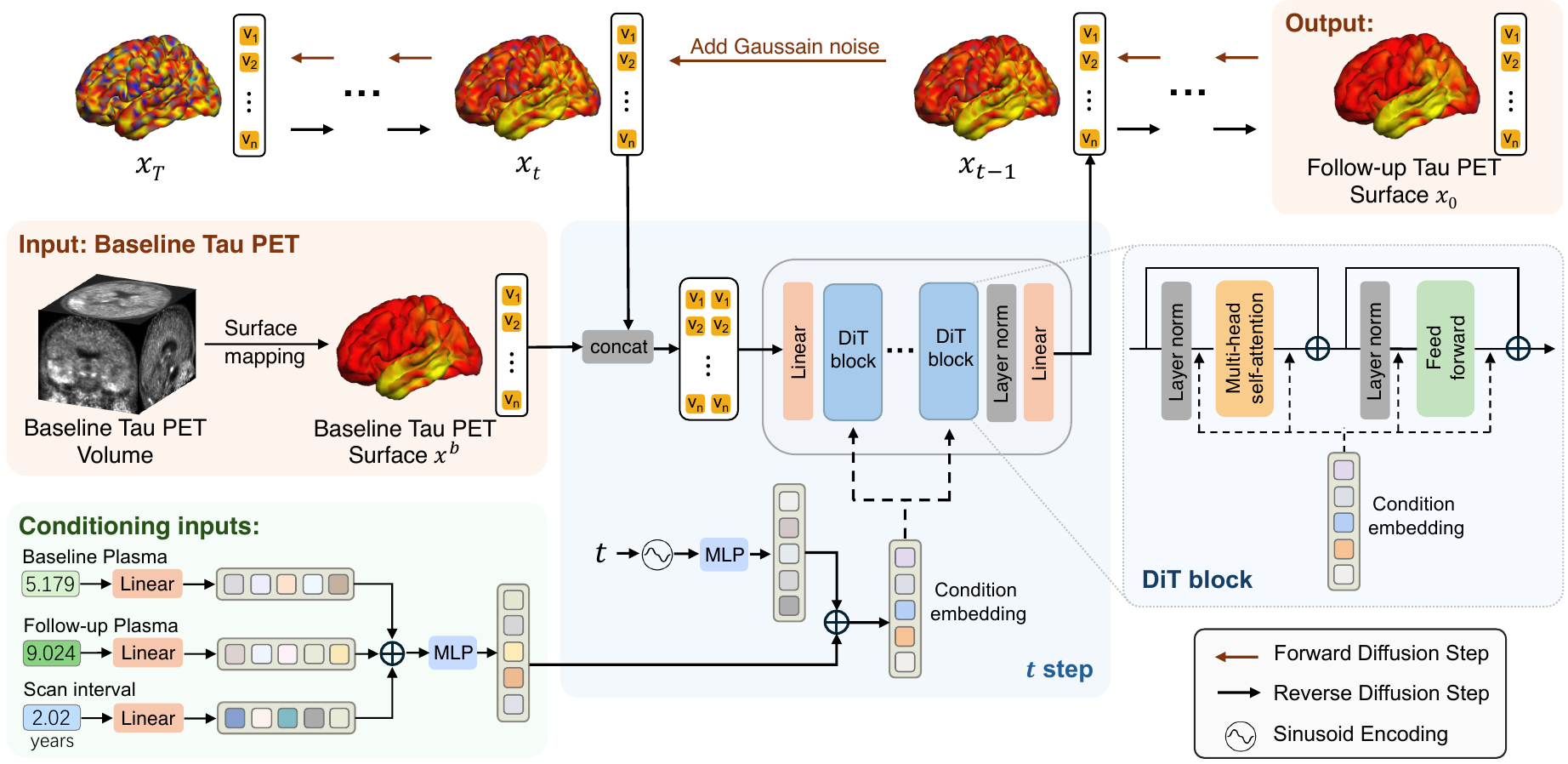}
  \caption{Diagram of the proposed pvDiT framework.}
  \label{fig:model_overview}
\end{figure}

Alzheimer's disease (AD) is a progressive neurodegenerative disorder characterized by a gradual decline in cognitive function and the ability to perform activities of daily living \citep{scheltens2021alzheimer}. AD-related pathological changes can begin many years before the onset of clinically apparent cognitive symptoms \citep{bateman2012clinical}, highlighting the importance of early detection and longitudinal monitoring of disease progression. Amyloid-$\beta$ (A$\beta$) deposits and tau neurofibrillary tangles (NFTs) are two major neuropathological hallmarks of AD. A$\beta$ deposits are more heterogeneously and randomly distributed, while the pathway of tau NFTs follows a more orderly spatial progression pattern \citep{braak1991neuropathological,thal2002phases}. According to Braak staging, tau NFTs initially emerge in the transentorhinal cortex, subsequently involve the entorhinal cortex and hippocampus, and eventually extend to widespread neocortical regions~\citep{braak1991neuropathological}. Tau positron emission tomography (PET) enables the \textit{in vivo} assessment of the regional distribution and burden of tau pathology \citep{schwarz2016regional}. Previous studies have demonstrated that the regional tau PET uptake is strongly associated with cognitive performance and can reflect the heterogeneity of AD in terms of both clinical manifestations and neuroanatomical involvement \citep{https://doi.org/10.1002/ana.24546,ossenkoppele2016tau}.

Longitudinal tau PET imaging enables the tracking of changes in cortical tau burden within individuals, making it a valuable tool for studying disease progression and evaluating therapeutic effects~\citep{pascoal2021longitudinal}. However, repeated PET imaging is subject to several limitations, including high examination costs, limited availability of scanners and radiotracers, and exposure to ionizing radiation. Plasma phosphorylated tau at threonine 217 (p-tau217) has emerged as a promising blood-based biomarker for AD, offering a more accessible means of monitoring disease progression. Plasma p-tau217 has demonstrated high diagnostic accuracy for AD and is strongly associated with tau burden measured by PET \citep{janelidze2021associations}. Longitudinal studies have also reported increases in plasma p-tau217 concentrations during the early stages of AD, supporting its potential utility in monitoring early disease progression \citep{mattsson2020longitudinal}. As blood collection is considerably less burdensome than PET imaging, plasma p-tau217 measurements can be obtained more frequently. However, plasma measurements alone cannot directly characterize the spatial distribution of tau NFTs across the cerebral cortex.

Given the complementary nature of these two modalities, we hypothesized that longitudinal plasma p-tau217 measurements could be integrated with baseline tau PET imaging to estimate regional changes in cortical tau burden. Specifically, a subject's baseline tau PET scan provides detailed information about the initial spatial distribution of cortical tau burden, whereas changes in plasma p-tau217 concentrations may provide complementary information about the extent of tau accumulation over time. Integrating these spatial and temporal sources of information may enable the synthesis of subject-specific follow-up cortical tau PET maps, facilitating the assessment of regional tau progression while reducing the cost and radiation exposure associated with repeated PET imaging.

In recent years, diffusion models have demonstrated remarkable performance in image synthesis. These models consist of a forward diffusion process that progressively adds noise to clean images and a learned reverse diffusion process that gradually removes noise to generate images from a noise distribution~\citep{ho2020denoisingdiffusionprobabilisticmodels,pmlr-v139-nichol21a,song2019generative}. To improve computational efficiency, latent diffusion models (LDMs) perform diffusion in a lower-dimensional latent space and support flexible conditional generation by incorporating external information, such as text embeddings, into the denoising network~\citep{rombach2022high,radford2021learningtransferablevisualmodels}. Diffusion Transformers (DiTs) further replace the commonly used U-Net denoising architecture with a Transformer that processes sequences of patch embeddings, enabling the modeling of long-range spatial dependencies through self-attention and demonstrating favorable scalability with increasing model size~\citep{peebles2023scalablediffusionmodelstransformers,esser2024scalingrectifiedflowtransformers,10203178}. More recently, pixel-space diffusion models have regained attention owing to their ability to perform diffusion directly in the original image space, thereby avoiding reconstruction errors associated with autoencoder-based compression and preserving fine-grained spatial information~\citep{Yu_2026_CVPR,li2026basicsletdenoisinggenerative,chen2025pixelflow}. Diffusion models have also been increasingly investigated for conditional medical image synthesis and longitudinal image prediction. For example, Med-DDPM~\citep{dorjsembe2024conditional} generates 3D brain MR images conditioned on semantic information. ADP-DiT~\citep{lee2026adp} and BrLP~\citep{puglisi2025brain} predict 2D or 3D follow-up brain MR images from baseline MRI and disease progression-related variables, such as the follow-up interval and demographic information. In the context of tau PET synthesis, TauGenNet \citep{gong2026taugennet} uses structural MRI as the anatomical constraint and a single plasma p-tau217 measurement as a condition to generate 3D tau PET images. However, TauGenNet does not use an existing baseline tau PET scan and therefore does not model within-subject changes in tau pathology across time points. Consequently, longitudinal prediction of subject-specific changes in tau PET remains largely unexplored.

To address this research gap, we propose a plasma-guided vertex-level Diffusion Transformer (pvDiT) for synthesizing a subject’s follow-up tau PET cortical-surface map from the corresponding baseline map and longitudinal plasma p-tau217 measurements. We first develop a preprocessing pipeline that maps longitudinal tau PET scans from the publicly available ADNI dataset \citep{mueller2005alzheimer} onto a common FreeSurfer cortical-surface template \citep{fischl2012freesurfer}, thereby establishing vertex-wise correspondence across subjects and imaging time points. Unlike approaches that operate in 3D voxel space or an autoencoder-compressed latent space, pvDiT performs diffusion directly in cortical-surface space. By focusing on cortical patterns of tau pathology, this representation reduces the input dimensionality while preserving fine-grained vertex-level standardized uptake value ratio (SUVR) measurements and avoiding potential reconstruction errors introduced by latent-space compression. pvDiT uses a Transformer denoiser in which self-attention adaptively capture long-range spatial dependencies among cortical vertices. Furthermore, a dedicated embedding module incorporates longitudinal plasma p-tau217 information into each DiT block, enabling plasma-guided synthesis throughout the reverse diffusion process.  In this way, pvDiT integrates the individualized spatial distribution provided by baseline tau PET with progression-related information provided by longitudinal plasma p-tau217 measurements to synthesize follow-up tau PET surface maps. By integrating the subject-specific spatial distribution of tau at baseline with temporal information derived from longitudinal plasma p-tau217 measures, pvDiT aims to capture individualized patterns of cortical tau progression. We evaluated the proposed framework using 210 longitudinal tau PET scan pairs from 113 ADNI participants and investigated the relationship between changes in plasma p-tau217 concentrations and predicted cortical tau accumulation.

\section{Methods}
\label{sec:method}

\subsection{Diffusion models and diffusion process}
\label{subsec:diffusion_background}

Let $\mathbf{x}_0 \in \mathbb{R}^{V}$ be a clean follow-up tau PET surface with $V$ vertices. A diffusion model defines a forward process that gradually adds Gaussian noise to $\mathbf{x}_0$ over $T$ steps \citep{ho2020denoisingdiffusionprobabilisticmodels}. At diffusion step $t$, the forward transition is
\begin{equation}
q(\mathbf{x}_t \mid \mathbf{x}_{t-1}) =
\mathcal{N}\!\left(
\sqrt{\alpha_t}\,\mathbf{x}_{t-1},
\beta_t\mathbf{I}
\right),
\label{eq:forward_markov}
\end{equation}
where $\beta_t$ is the variance schedule and $\alpha_t=1-\beta_t$. By defining
$\bar{\alpha}_t=\prod_{s=1}^{t}\alpha_s$, a noisy sample at any timestep can be generated directly as
\begin{equation}
\mathbf{x}_t=
\sqrt{\bar{\alpha}_t}\,\mathbf{x}_0+
\sqrt{1-\bar{\alpha}_t}\,\boldsymbol{\epsilon},
\qquad
\boldsymbol{\epsilon}\sim\mathcal{N}(\mathbf{0},\mathbf{I}).
\label{eq:forward_reparameterization}
\end{equation}
The posterior of $\mathbf{x}_{t-1}$ conditioned on $\mathbf{x}_t$ and $\mathbf{x}_0$ also has a closed form as
\begin{equation}
q(\mathbf{x}_{t-1}\mid\mathbf{x}_t,\mathbf{x}_0)=
\mathcal{N}\!\left(
\widetilde{\boldsymbol{\mu}}_t(\mathbf{x}_t,\mathbf{x}_0),
\widetilde{\beta}_t\mathbf{I}
\right),
\label{eq:forward_posterior}
\end{equation}
where
\begin{equation}
\begin{aligned}
\widetilde{\boldsymbol{\mu}}_t
&=
\frac{\sqrt{\bar{\alpha}_{t-1}}\beta_t}{1-\bar{\alpha}_t}
\mathbf{x}_0+
\frac{\sqrt{\alpha_t}(1-\bar{\alpha}_{t-1})}{1-\bar{\alpha}_t}
\mathbf{x}_t, \\
\widetilde{\beta}_t
&=\frac{1-\bar{\alpha}_{t-1}}{1-\bar{\alpha}_t}\beta_t.
\end{aligned}
\label{eq:posterior_parameters}
\end{equation}
As $t$ increases, the contribution of $\mathbf{x}_0$ decreases and $\mathbf{x}_T$ approaches a standard Gaussian distribution. In the reverse diffusion process, the generation of $\mathbf{x}_0$ starts from this standard Gaussian distribution and follows a learned reverse process conditioned on auxiliary information $\mathcal{C}$. Each reverse denoising step is modeled as
\begin{equation}
p_{\theta}(\mathbf{x}_{t-1}\mid\mathbf{x}_t,\mathcal{C})=
\mathcal{N}\!\left(
\boldsymbol{\mu}_{\theta}(\mathbf{x}_t,t,\mathcal{C}),
\boldsymbol{\Sigma}_{\theta}(\mathbf{x}_t,t,\mathcal{C})
\right),
\label{eq:reverse_transition}
\end{equation}
where $\theta$ denotes the learned model parameters. A sample from this reverse distribution is generated through the ancestral sampling update
\begin{equation}
\mathbf{x}_{t-1}=
\boldsymbol{\mu}_{\theta}(\mathbf{x}_t,t,\mathcal{C})+
\boldsymbol{\sigma}_{\theta,t}\odot\mathbf{z},
\qquad
\mathbf{z}\sim\mathcal{N}(\mathbf{0},\mathbf{I}),
\label{eq:reverse_sampling}
\end{equation}
where $\mathbf{z}$ is sampled for $t>1$ and is set to zero at the final reverse step. The mean and standard deviation in this sampling update are determined from two network outputs as follows.

Solving Eq.~\eqref{eq:forward_reparameterization} for $\mathbf{x}_0$ and substituting it into the posterior mean in Eq.~\eqref{eq:posterior_parameters} gives the noise-parameterized reverse mean. Replacing the unknown noise with its network estimate yields
\begin{equation}
\boldsymbol{\mu}_{\theta}(\mathbf{x}_t,t,\mathcal{C})=
\frac{1}{\sqrt{\alpha_t}}
\left(
\mathbf{x}_t-
\frac{\beta_t}{\sqrt{1-\bar{\alpha}_t}}
\boldsymbol{\epsilon}_{\theta}(\mathbf{x}_t,t,\mathcal{C})
\right).
\label{eq:reverse_mean}
\end{equation}
Following the DiT, the standard deviation uses a learned-range variance parameterization:
\begin{equation}
\begin{aligned}
\rho_{\theta,t,i}
&=\frac{r_{\theta,t,i}+1}{2}, \\
\log\sigma^{2}_{\theta,t,i}
&=(1-\rho_{\theta,t,i})
\log\widetilde{\beta}_{t,\mathrm{clip}}+
\rho_{\theta,t,i}\log\beta_t, \\
\left[\boldsymbol{\sigma}_{\theta,t}\right]_i
&=\exp\!\left(\frac{1}{2}\log\sigma^{2}_{\theta,t,i}\right),
\qquad i=1,\ldots,V,
\end{aligned}
\label{eq:learned_range_variance}
\end{equation}
where $r_{\theta,t,i}$ is the $i$th element of the predicted learned-range parameter $\mathbf{r}_{\theta}(\mathbf{x}_t,t,\mathcal{C})$, and $\widetilde{\beta}_{t,\mathrm{clip}}$ is the numerically clipped posterior variance from Eq.~\eqref{eq:posterior_parameters}. The covariance in Eq.~\eqref{eq:reverse_transition} is therefore $\boldsymbol{\Sigma}_{\theta}=\operatorname{diag}
(\sigma^{2}_{\theta,t,1},\ldots,\sigma^{2}_{\theta,t,V})$. Thus, pvDiT predicts two vertex-wise quantities: the noise $\boldsymbol{\epsilon}_{\theta}(\mathbf{x}_t,t,\mathcal{C})$, which determines the reverse mean, and $\mathbf{r}_{\theta}$, which determines the reverse variance and standard deviation.

We use $T=1000$ discrete diffusion steps with a linear $\beta_t$ schedule. During training, a timestep is sampled uniformly as $t\sim\mathcal{U}\{1,\ldots,T\}$, and $\mathbf{x}_t$ is obtained directly from Eq.~\eqref{eq:forward_reparameterization}. The construction of the model input, condition set $\mathcal{C}$, and two prediction outputs is detailed in Sec.~\ref{subsec:model_design}. Following the training formulation of IDDPM \citep{pmlr-v139-nichol21a}, the two outputs are optimized jointly using
\begin{equation}
\mathcal{L}_{\mathrm{train}}=
\mathbb{E}_{\mathbf{x}_0,t,\boldsymbol{\epsilon}}\left[
\frac{1}{V}
\left\|
\boldsymbol{\epsilon}-
\boldsymbol{\epsilon}_{\theta}(\mathbf{x}_t,t,\mathcal{C})
\right\|_2^2
\right]
+\lambda_{\mathrm{VLB}}\mathcal{L}_{\mathrm{VLB}},
\qquad \lambda_{\mathrm{VLB}}=10^{-3},
\label{eq:hybrid_training_loss}
\end{equation}
where the first term trains the noise prediction and $\mathcal{L}_{\mathrm{VLB}}$ trains $\mathbf{r}_{\theta}$ through the variational lower bound of the reverse process. The noise-prediction branch is detached when evaluating $\mathcal{L}_{\mathrm{VLB}}$, so this term updates only the variance prediction. An exponential moving average (EMA) of the model parameters is maintained throughout training and used for inference.

For inference, we form a 250-step respaced reverse trajectory by retaining 250 approximately equally spaced timesteps from the 1000-step training schedule. The effective $\beta_t$ values for the retained transitions are recalculated so that their cumulative noise levels match those of the full schedule. Starting from $\mathbf{x}_T\sim\mathcal{N}(\mathbf{0},\mathbf{I})$, the EMA model evaluates the reverse mean and standard deviation using Eqs.~\eqref{eq:reverse_mean} and~\eqref{eq:learned_range_variance}, respectively, and then applies the ancestral update in Eq.~\eqref{eq:reverse_sampling} under the condition set $\mathcal{C}$ at each retained timestep. The final $\mathbf{x}_0$ is mapped back to the original SUVR scale.

\subsection{Plasma-guided vertex-level diffusion Transformer}
\label{subsec:model_design}

Figure~\ref{fig:model_overview} illustrates the diagram of the proposed pvDiT framework, in which 3D tau PET images are mapped onto a common cortical surface, and the diffusion process is performed directly on the resulting vertex-wise SUVR maps. The forward diffusion process progressively adds Gaussian noise to the follow-up tau PET surface, ultimately yielding a noised surface that follows a standard Gaussian distribution. In the reverse denoising process, a sample is first randomly drawn from a standard Gaussian distribution. Guided by the baseline surface and plasma condition information, pvDiT predicts the noise and variance from the sample and iteratively denoises it to generate the corresponding follow-up surface. The baseline surface is concatenated vertex-wise to the noised surface at each denoising step, while plasma and timestep information are jointly injected into every DiT block of the pvDiT via an embedding module to guide the generation process.

\subsubsection{Problem formulation and surface representation}
\label{subsubsec:problem_formulation}

For a longitudinal pair, let $\mathbf{x}^{b}\in\mathbb{R}^{V}$ and
$\mathbf{x}^{f}\in\mathbb{R}^{V}$ denote the baseline and follow-up tau PET surfaces, and let $p^{b}$ and $p^{f}$ denote their paired plasma p-tau217 measurements. We also use the elapsed time between the two scans, $\Delta t_{\mathrm{scan}}$, as a condition. Let $\mathcal{C}=\{\mathbf{x}^{b},p^{b},p^{f},\Delta t_{\mathrm{scan}}\}$ denote the complete condition set, so the prediction task can be written as
\begin{equation}
p_{\theta}\!\left(\mathbf{x}^{f}\mid\mathcal{C}\right)=
p_{\theta}\!\left(\mathbf{x}^{f}\mid
\mathbf{x}^{b},p^{b},p^{f},\Delta t_{\mathrm{scan}}\right).
\label{eq:conditional_distribution}
\end{equation}
\begin{table}[t]
\centering
\caption{Distribution of eligible tau PET scans and plasma p-tau217 ranges. For
participants, the latest available matched plasma value is used; for longitudinal pairs, the follow-up plasma value is used.}
\label{tab:cohort_distribution}
\label{tab:plasma_distribution}
\small
\setlength{\tabcolsep}{5pt}
\begin{tabular}[t]{lrrrr}
\toprule
\multicolumn{5}{c}{\textbf{(a) Tau PET scans per participant}} \\
\cmidrule(lr){1-5}
Number of scans & 2 & 3 & 4 & Total \\
Participants & 78 & 26 & 9 & 113 \\
\bottomrule
\end{tabular}\hspace{2.25em}%
\begin{tabular}[t]{lrrrrr}
\toprule
\multicolumn{6}{c}{\textbf{(b) Plasma p-tau217 distribution}} \\
\cmidrule(lr){1-6}
 & 0--2 & 2--5 & 5--8 & $>8$ & Total \\
Participants & 60 & 32 & 13 & 8 & 113 \\
Pairs & 116 & 61 & 18 & 15 & 210 \\
\bottomrule
\end{tabular}
\end{table}
All tau PET scans are mapped to a common FreeSurfer surface template, which establishes
a one-to-one correspondence between cortical vertices across participants. Compared with a volumetric representation, this surface representation removes non-cortical voxels and reduces the input size while retaining the spatial distribution of cortical tau burden. The baseline surface provides subject-specific spatial information, whereas the two plasma values and scan interval describe the longitudinal setting of the prediction.

\begin{figure}[t]
\centering
\includegraphics[width=0.92\linewidth]{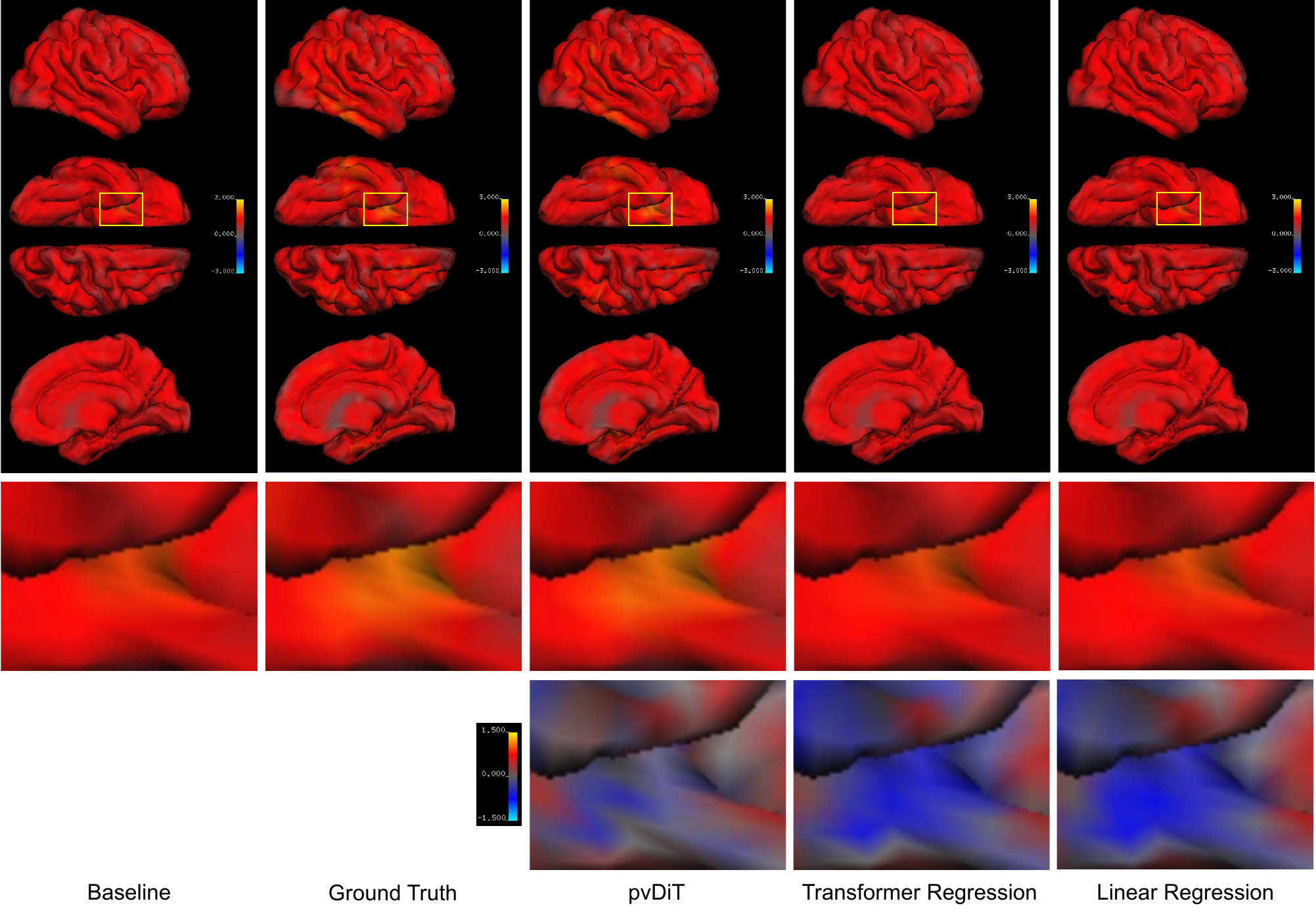}
\caption{Representative longitudinal tau PET surface predictions for slow progression. This example shows slow AD progression with baseline p-tau217 $=5.029$, follow-up p-tau217 $=5.774$, and a scan interval of 5.45 years. The columns show the baseline surface, measured follow-up surface, pvDiT prediction, Transformer regression prediction, and linear regression prediction from left to right. The rows show the prediction results over the entire brain surface, the zoomed-in regions, and the error maps obtained by subtracting the ground truth from each model’s predictions.}
\label{fig:slow_progression}
\end{figure}

\subsubsection{Vertex tokenization and condition embedding}
\label{subsubsec:embeddings}

At diffusion step $t$, the noised follow-up SUVR value $x_{t,i}$ and the baseline SUVR value $x^{b}_{i}$ at the same cortical vertex $i$ are concatenated to form a two-dimensional vertex feature vector:
\begin{equation}
\mathbf{z}_{t,i}=
\begin{bmatrix}x_{t,i} & x^{b}_{i}\end{bmatrix}^{\mathsf{T}}
\in\mathbb{R}^{2}.
\label{eq:vertex_input}
\end{equation}
Each vertex feature vector is treated as an individual token. A shared linear input layer projects the concatenated vector $\mathbf{z}_{t,i}$ into the model embedding space, after which a vertex-specific positional embedding $\mathbf{e}^{\mathrm{pos}}_{i}$ is added to encode the location of vertex $i$
on the common cortical template:
\begin{equation}
\mathbf{h}_{0,i}=\operatorname{Linear}_{\mathrm{in}}(\mathbf{z}_{t,i})
+\mathbf{e}^{\mathrm{pos}}_{i},
\qquad i=1,\ldots,V.
\label{eq:vertex_embedding}
\end{equation}
Because no neighboring vertices are grouped into patches, this vertex-wise tokenization preserves a one-to-one alignment between the input and output tokens and the original cortical vertices.

The scalar conditions consist of the normalized baseline plasma value, follow-up plasma value, and scan interval. Each feature is projected by a separate linear layer, after which the three feature embeddings are summed and passed through an MLP:
\begin{equation}
\mathbf{y}_{\mathrm{emb}}=
\operatorname{MLP}_{y}\!\left(
\sum_{j\in\{b,f,\Delta\}}
\operatorname{Linear}_{j}(\widetilde{y}_{j})
\right),
\qquad
\widetilde{\mathbf{y}}=
[\widetilde{p}^{b},\widetilde{p}^{f},
\widetilde{\Delta t}_{\mathrm{scan}}]^{\mathsf{T}}.
\label{eq:condition_embedding}
\end{equation}
The diffusion timestep is encoded separately using a sinusoidal embedding $\boldsymbol{\phi}(t)$ followed by an MLP. The timestep and scalar-condition embeddings are then added to obtain the conditioning vector used by all DiT blocks:
\begin{equation}
\mathbf{t}_{\mathrm{emb}}=\operatorname{MLP}_{t}
(\boldsymbol{\phi}(t)),
\qquad
\mathbf{c}=\mathbf{t}_{\mathrm{emb}}+\mathbf{y}_{\mathrm{emb}}.
\label{eq:combined_condition}
\end{equation}

\begin{figure}[t]
\centering
\includegraphics[width=0.92\linewidth]{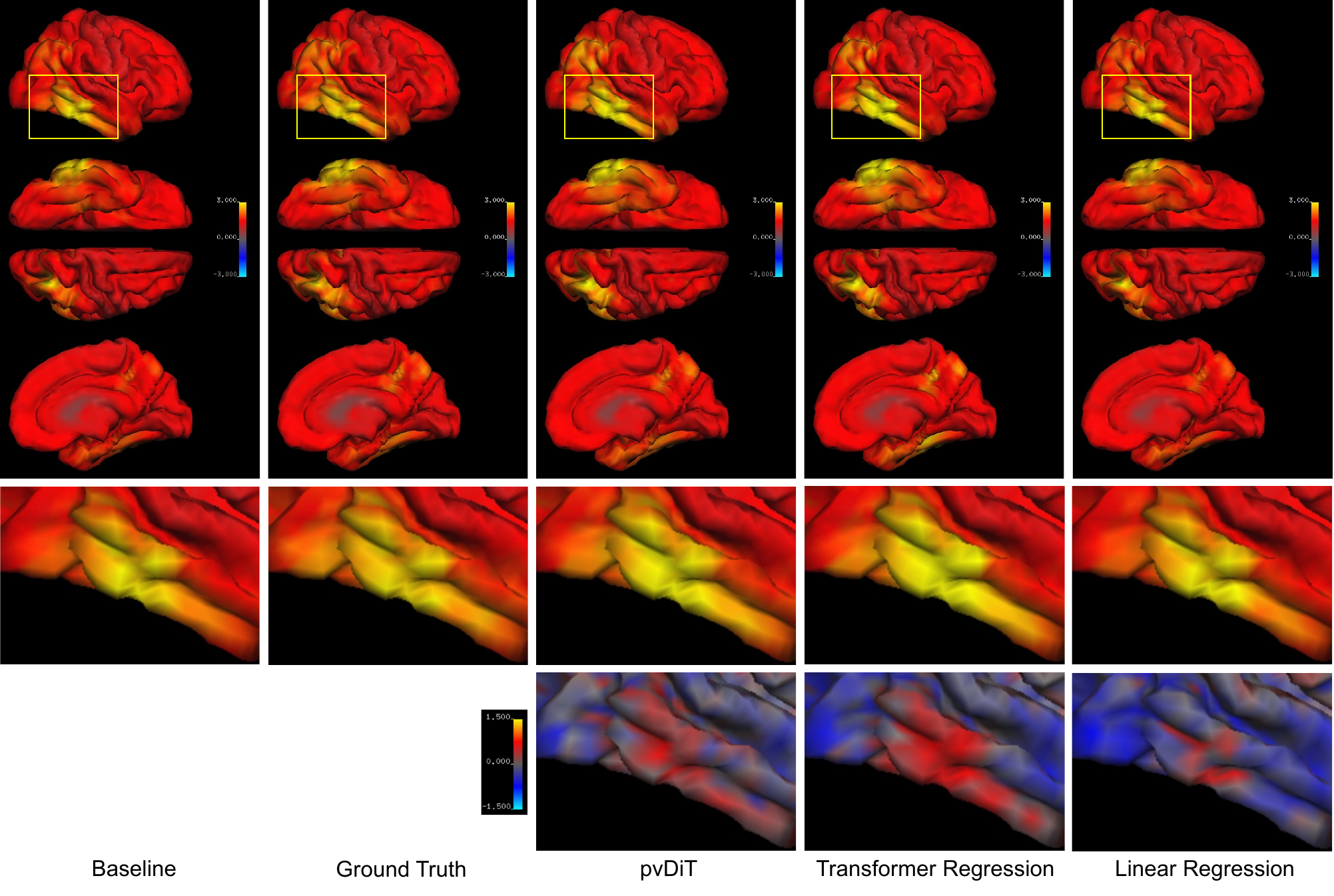}
\caption{Representative longitudinal tau PET surface predictions for fast progression. The example above shows fast AD progression with baseline p-tau217 $=8.723$, follow-up p-tau217 $=10.477$, and a scan interval of 1.48 years. The columns show the baseline surface, follow-up ground truth, pvDiT prediction, Transformer regression prediction, and linear regression results from left to right. Key regions are enlarged in the second row. The error maps in the third row show the differences between each synthesized surface and the ground-truth measurements, where red indicates overestimation and blue indicates underestimation. All five surfaces use the same color scale.}
\label{fig:fast_progression}
\end{figure}

\subsubsection{Vertex-level DiT backbone}
\label{subsubsec:dit_backbone}
The original DiT framework uses a variational autoencoder (VAE) to compress input images into a lower-dimensional latent space, where the diffusion process is performed~\citep{peebles2023scalablediffusionmodelstransformers}. However, the lossy nature of VAE-based compression may introduce reconstruction errors and lead to the loss of fine-grained quantitative information~\citep{Yu_2026_CVPR}. In the proposed pvDiT framework, diffusion is performed directly on the vertex-wise SUVR maps of the cortical surface. This formulation maintains a one-to-one correspondence between the elements of each diffusion state and the cortical surface vertices throughout the diffusion process, thereby avoiding reconstruction errors associated with latent space compression. Furthermore, representing each cortical vertex as an individual token eliminates the need for the patching and unpatching operations commonly used in image-based DiTs. The resulting token sequence is processed by 12 DiT blocks, each employing multi-head self-attention across all vertex tokens to capture long-range spatial dependencies among cortical locations while preserving the vertex-wise representation.

Following the conditioning design of the original DiT~\citep{peebles2023scalablediffusionmodelstransformers}, the conditioning vector \(\mathbf{c}\) defined in Eq.~\eqref{eq:combined_condition} is incorporated into each DiT block through adaLN-Zero. Within each block, a SiLU-MLP maps the condition to separate scale, shift, and residual-gating parameters for the self-attention and MLP branches. The scale and shift vectors modulate the layer-normalized features, whereas the gating vectors control the two residual updates. These modulation layers are initialized to output zeros, so each block begins as an identity mapping and gradually learns how the diffusion timestep and longitudinal conditions should affect the vertex features. After the last block, an adaptive normalization layer and a pointwise output head predict the Gaussian noise $\boldsymbol{\epsilon}_{\theta}$ and
learned-range variance parameter $\mathbf{r}_{\theta}$ at each vertex, completing a vertex-to-vertex denoising step illustrated in Fig.~\ref{fig:model_overview}.

\section{Experiments}
\label{sec:experiments}

\subsection{Dataset}
\label{subsec:dataset}

\subsubsection{Dataset construction and preprocessing}
\label{subsubsec:preprocessing}

The longitudinal cortical-surface dataset used in our experiments was constructed from ADNI \citep{mueller2005alzheimer} imaging and plasma data through a nine-step preprocessing pipeline. The procedure consisted of cohort screening, DICOM-to-NIfTI conversion, FreeSurfer-based MRI processing, longitudinal PET registration, SUVR normalization, cortical surface mapping, construction of longitudinal image pairs, plasma data matching, and participant-level data partitioning.

We first selected participants from ADNI with at least two tau PET scans to enable longitudinal analysis and at least one T1-weighted MRI scan suitable for subsequent MRI-based FreeSurfer processing \citep{fischl2012freesurfer}. The PET and T1-weighted MRI data distributed in DICOM format were then converted to NIfTI, while images already available as NIfTI were retained. Each T1-weighted MRI was processed with the FreeSurfer \texttt{recon-all} standard workflow. This workflow performs intensity normalization and skull stripping, segments brain structures, reconstructs the white-matter and pial cortical surfaces, corrects surface topology, and provides anatomical parcellations and surface registration. The resulting subject-specific anatomy served as the reference space for subsequent PET processing.

\begin{table}[t]
\centering
\caption{Quantitative comparison of pvDiT, Transformer regression, and linear regression. Bold indicates the best value for each metric and region.}
\label{tab:main_results}
\footnotesize
\setlength{\tabcolsep}{4pt}
\begin{tabular*}{\linewidth}{@{\extracolsep{\fill}}lcccccc@{}}
\toprule
\multirow{2}{*}{Region} & \multicolumn{2}{c}{pvDiT} &
\multicolumn{2}{c}{Transformer regression} &
\multicolumn{2}{c}{Linear regression} \\
\cmidrule(lr){2-3}\cmidrule(lr){4-5}\cmidrule(lr){6-7}
 & NRMSE $\downarrow$ & SSIM $\uparrow$
 & NRMSE $\downarrow$ & SSIM $\uparrow$
 & NRMSE $\downarrow$ & SSIM $\uparrow$ \\
\midrule
Overall             & \textbf{0.118} & 0.881          & 0.138 & \textbf{0.885} & 0.124 & 0.877 \\
Entorhinal          & \textbf{0.120} & \textbf{0.854} & 0.143 & 0.850          & 0.123 & 0.853 \\
Parahippocampal     & \textbf{0.114} & \textbf{0.874} & 0.132 & 0.872          & 0.120 & 0.864 \\
Fusiform            & \textbf{0.105} & \textbf{0.893} & 0.130 & 0.886          & 0.113 & 0.879 \\
Inferior temporal   & \textbf{0.103} & \textbf{0.888} & 0.124 & 0.886          & 0.112 & 0.879 \\
Posterior cingulate & \textbf{0.112} & 0.861          & 0.125 & \textbf{0.871} & 0.118 & 0.861 \\
\bottomrule
\end{tabular*}
\end{table}

Longitudinal tau PET images were aligned using rigid registration. For each participant, the most recent PET scan was selected as the registration reference and registered to the corresponding T1-weighted MR image in FreeSurfer space. Each remaining PET scan was rigidly registered to the reference PET scan, and the resulting PET-to-PET transformation was composed with the reference PET-to-MRI transformation. Each original PET volume was then resampled directly into the subject-specific FreeSurfer MRI space. This strategy required only one direct PET-to-MRI registration per participant and a single resampling operation per PET volume, thereby minimizing interpolation-related image blurring.

Following registration, SUVR images were generated by normalizing the voxel intensities of each PET image to the mean uptake within the corresponding cerebellar gray matter reference region. Each SUVR image was subsequently projected onto the cortical surface using FreeSurfer~\citep{fischl2012freesurfer}. Specifically, SUVR values were sampled using trilinear interpolation at a projection fraction of 0.5, corresponding to the midpoint between the white matter and pial surfaces. The resulting cortical surface maps were resampled onto the common FreeSurfer \texttt{fsaverage4} template, comprising 2,562 vertices per hemisphere. This procedure established consistent vertex-wise correspondence across participants and imaging time points.

For each participant, all possible pairs of chronologically ordered tau PET scans were constructed, allowing participants with more than two imaging visits to contribute multiple longitudinal pairs. Each PET scan was matched to a plasma p-tau217 measurement obtained within three months of the corresponding PET acquisition date. When multiple plasma measurements were available within this time window, the measurement closest to the PET acquisition date was selected. Longitudinal pairs were retained only if matched plasma p-tau217 measurements were available at both baseline and follow-up. Finally, participants were assigned to the training, validation, and test sets in an 80\%/10\%/10\% ratio. Partitioning was performed at the participant level so that no participant contributed scans or longitudinal pairs to more than one set.
\subsubsection{Cohort characteristics and data distribution}
\label{subsubsec:cohort_characteristics}
The final cohort comprised 113 participants who contributed 270 eligible tau PET scans. As shown in Table~\ref{tab:cohort_distribution}(a), 78 participants underwent two tau PET scans, 26 underwent three scans, and 9 underwent four scans. Constructing all possible longitudinal scan pairs within each participant yielded a total of 210 longitudinal pairs. Table~\ref{tab:cohort_distribution}(b) summarizes the distribution of plasma p-tau217 levels across participants and longitudinal scan pairs. Participants were categorized according to their most recent matched plasma p-tau217 measurement, whereas longitudinal pairs were categorized according to the corresponding follow-up plasma p-tau217 measurement. Of the 210 longitudinal pairs, 177 (84.3\%) fell within the two lowest plasma p-tau217 ranges, including 116 pairs in the 0--2 range and 61 pairs in the 2--5 range. The remaining 33 pairs were distributed across the two higher plasma p-tau217 ranges.

\begin{figure}[t]
\centering
\includegraphics[width=0.94\linewidth]{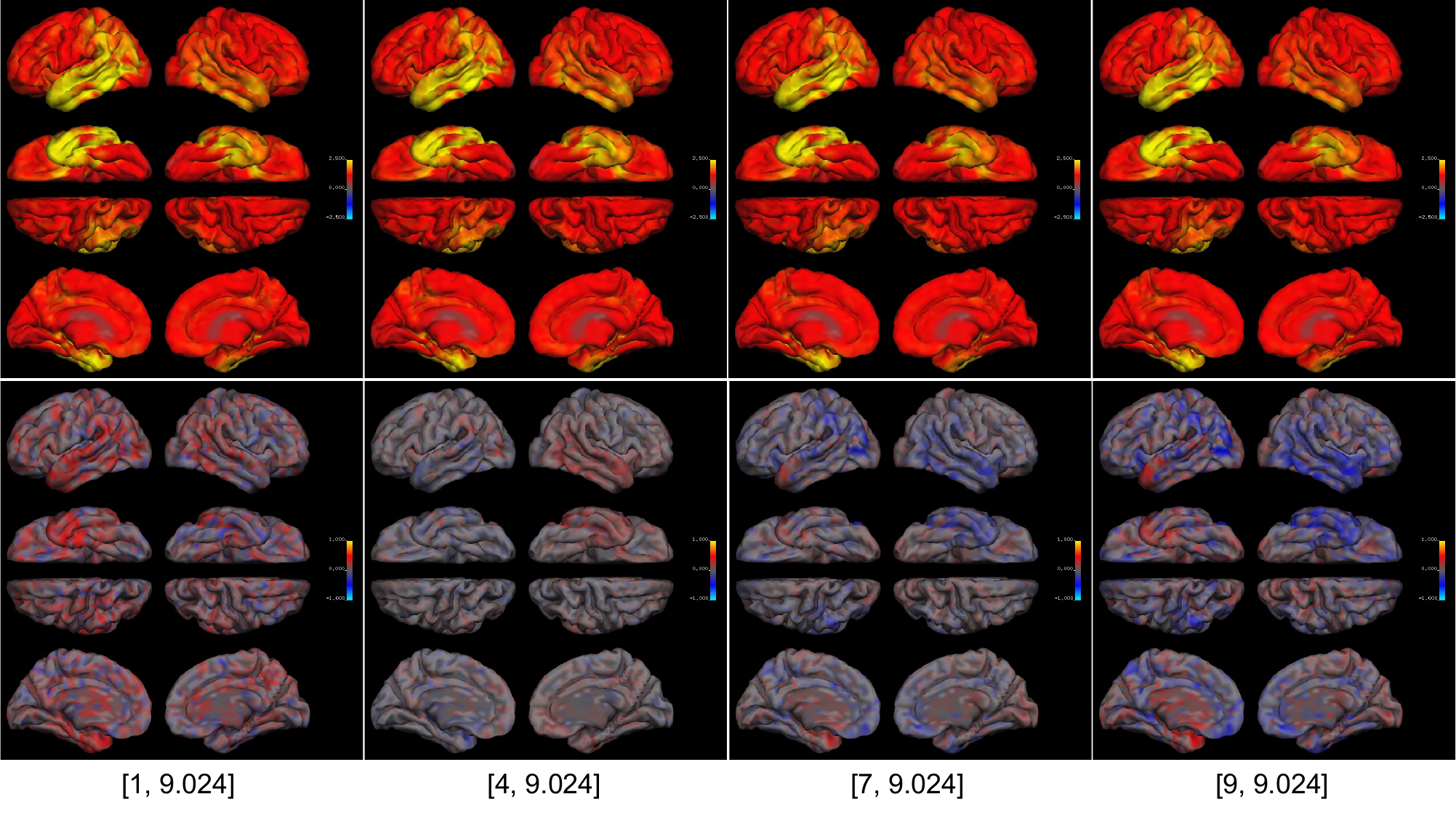}
\caption{Sensitivity of pvDiT predictions to baseline p-tau217. Baseline p-tau217 is varied over 1, 4, 7, and 9 while follow-up p-tau217 is fixed at 9.024. The upper row shows the predicted follow-up tau PET surfaces, and the lower row shows the corresponding difference maps relative to the prediction obtained using the original plasma pair [5.179, 9.024]. The baseline tau PET surface and scan interval are fixed across all conditions.}
\label{fig:baseline_plasma_sensitivity}
\end{figure}

\subsection{Implementation details}
\label{subsec:implementation}

All models were implemented in PyTorch. SUVR values were clipped to $[0,5]$ and linearly mapped to $[-1,1]$ before being supplied as the network input. Each hemisphere was represented on the \texttt{fsaverage4} surface with 2,562 vertices. The pvDiT backbone used a token dimension of 256, 12 DiT blocks, and 4 attention heads.

The proposed pvDiT model was trained for 2,000,000 iterations using the AdamW optimizer with a learning rate of \(1\times10^{-4}\), zero weight decay, and a global batch size of 4. Training was performed using 32-bit floating-point precision (FP32). The diffusion process consisted of 1,000 timesteps with a linear \(\beta_t\) schedule and a learned-range variance parameterization. An exponential moving average (EMA) of the model parameters was maintained throughout training with a decay factor of 0.9999. During inference, the EMA model was used with the 250-step respaced ancestral DDPM sampling procedure described in Section~\ref{subsec:diffusion_background}. All experiments were conducted on a single NVIDIA B200 GPU with 8 CPU cores and 64 GB of system memory.

For comparison, we implemented a Transformer-based regression model and an ordinary least-squares (OLS) linear regression model. The Transformer regression model employed the same Transformer backbone as pvDiT and directly predicted the follow-up cortical SUVR map from the baseline SUVR map, baseline and follow-up plasma p-tau217 measurements, and scan interval in a single forward pass. The OLS regression was fitted separately for each cortical vertex in each hemisphere. For hemisphere $h\in\{\mathrm{lh},\mathrm{rh}\}$ and vertex $v$, the predicted
follow-up SUVR was
\begin{equation}
\widehat{y}_{h,v}
=\beta_{0}^{(h)}(v)
+\beta_{1}^{(h)}(v)c_h(v)
+\beta_{2}^{(h)}(v)z_{p_0}
+\beta_{3}^{(h)}(v)z_{p_1}
+\beta_{4}^{(h)}(v)z_{\Delta t},
\label{eq:linear_regression_baseline}
\end{equation}
where $c_h(v)$ denotes the baseline surface SUVR at vertex $v$, and $z_{p_0}$, $z_{p_1}$, and $z_{\Delta t}$ denote the standardized baseline p-tau217, follow-up p-tau217, and scan-interval values, respectively. Thus, the vertex-wise design vector was
$[1,c_h(v),z_{p_0},z_{p_1},z_{\Delta t}]$, comprising an intercept and four main effects. No interaction terms were included.

\subsection{Evaluation metrics}
\label{subsec:metrics}

All metrics were calculated after mapping the predicted and reference surfaces back to the original SUVR scale. We used normalized root-mean-square error (NRMSE) to measure errors in regional mean uptake. Let $N_g$ be the number of test pairs in group $g$, and let $\mathcal{V}_k$ be the set of vertices in region $k$. For pair $i$, the mean real and predicted SUVR values in this region are
\begin{equation}
R^{\mathrm{real}}_{i,g,k}=
\frac{1}{|\mathcal{V}_k|}\sum_{v\in\mathcal{V}_k}x^{\mathrm{real}}_{i,v},
\qquad
R^{\mathrm{pred}}_{i,g,k}=
\frac{1}{|\mathcal{V}_k|}\sum_{v\in\mathcal{V}_k}x^{\mathrm{pred}}_{i,v}.
\label{eq:regional_mean_suvr}
\end{equation}
The corresponding group-level means are
\begin{equation}
\overline{R}^{\mathrm{real}}_{g,k}=
\frac{1}{N_g}\sum_{i=1}^{N_g}R^{\mathrm{real}}_{i,g,k},
\qquad
\overline{R}^{\mathrm{pred}}_{g,k}=
\frac{1}{N_g}\sum_{i=1}^{N_g}R^{\mathrm{pred}}_{i,g,k}.
\label{eq:group_mean_suvr}
\end{equation}
NRMSE was calculated from the regional mean SUVR values as
\begin{equation}
\operatorname{NRMSE}_{g,k}=
\frac{
\sqrt{\dfrac{1}{N_g}\displaystyle\sum_{i=1}^{N_g}
\left(R^{\mathrm{real}}_{i,g,k}-R^{\mathrm{pred}}_{i,g,k}\right)^2}
}{\overline{R}^{\mathrm{real}}_{g,k}}.
\label{eq:nrmse}
\end{equation}
Lower NRMSE indicates more accurate prediction of regional mean tau burden. For the main comparison, all test pairs were treated as one group. The index $g$ can denote the follow-up plasma ranges in Table~\ref{tab:plasma_distribution} for plasma-stratified evaluation.

The structural similarity index measure (SSIM) was used to compare the spatial patterns of the predicted and real vertex values \citep{1284395}:
\begin{equation}
\operatorname{SSIM}(\mathbf{x},\widehat{\mathbf{x}})=
\frac{
(2\mu_{x}\mu_{\widehat{x}}+C_1)
(2\sigma_{x\widehat{x}}+C_2)
}{
(\mu_x^2+\mu_{\widehat{x}}^2+C_1)
(\sigma_x^2+\sigma_{\widehat{x}}^2+C_2)
}.
\label{eq:ssim}
\end{equation}
Here, $\mu_x$ and $\mu_{\widehat{x}}$ are the mean vertex values, $\sigma_x^2$ and $\sigma_{\widehat{x}}^2$ are their variances, $\sigma_{x\widehat{x}}$ is their covariance, and $C_1$ and $C_2$ are stabilizing constants. SSIM was calculated for each test pair and then averaged over the relevant group. 

Both metrics were calculated over the whole cortical surface and in five AD-related regions: the entorhinal, parahippocampal, fusiform, inferior temporal, and posterior cingulate cortices. These regions were defined using the Desikan--Killiany cortical parcellation \citep{desikan2006automated}. The selected regions encompass cortical areas involved across early and intermediate stages of tau accumulation \citep{braak1991neuropathological,pascoal2021longitudinal}. For the whole-cortex calculation, all cortical vertices were treated as one region.

\section{Results}
\label{sec:results}

\subsection{Quantitative and qualitative results}
\label{subsec:quantitative_results}
\label{subsec:visual_results}

\subsubsection{Quantitative comparison}
\label{subsubsec:quantitative_comparison}

Table~\ref{tab:main_results} compares pvDiT with the Transformer regression and linear regression models. pvDiT achieved the lowest NRMSE for the whole cortex and all five AD-related regions. Relative to Transformer regression, pvDiT reduced whole-cortex NRMSE from 0.138 to 0.118, corresponding to a 14.5\% relative reduction. The regional reductions ranged from 10.4\% in the posterior cingulate cortex to 19.2\% in the fusiform cortex. Relative to linear regression, pvDiT reduced whole-cortex NRMSE from 0.124 to 0.118, a 4.8\% relative reduction, with regional reductions ranging from 2.4\% in the entorhinal cortex to 8.0\% in the inferior temporal cortex.

For SSIM, pvDiT achieved the highest values in the entorhinal, parahippocampal, fusiform, and inferior temporal cortices. Across these four regions, its improvements ranged from 0.002 to 0.007 over Transformer regression and from 0.001 to 0.014 over linear regression. Transformer regression retained the highest SSIM for the whole cortex and the posterior cingulate cortex, while linear regression did not exceed pvDiT in any evaluation region and tied it in the posterior cingulate cortex. Overall, the regional results favored pvDiT in the temporal areas most closely associated with early-to-intermediate tau spread, which is of great significance for predicting the early progression of Alzheimer's disease.

\begin{table}[t]
\centering
\caption{Ablation of plasma p-tau217 conditioning. Bold indicates the best value for each metric and region.}
\label{tab:ablation}
\footnotesize
\setlength{\tabcolsep}{4pt}
\begin{tabular*}{\linewidth}{@{\extracolsep{\fill}}lcccccc@{}}
\toprule
\multirow{2}{*}{Region} & \multicolumn{2}{c}{No plasma} &
\multicolumn{2}{c}{Follow-up plasma only} &
\multicolumn{2}{c}{Baseline $+$ follow-up plasma} \\
\cmidrule(lr){2-3}\cmidrule(lr){4-5}\cmidrule(lr){6-7}
 & NRMSE $\downarrow$ & SSIM $\uparrow$
 & NRMSE $\downarrow$ & SSIM $\uparrow$
 & NRMSE $\downarrow$ & SSIM $\uparrow$ \\
\midrule
Overall & 0.125 & 0.868 & 0.122 & 0.875 & \textbf{0.118} & \textbf{0.881} \\
Entorhinal & 0.121 & 0.849 & 0.126 & 0.850 & \textbf{0.120} & \textbf{0.854} \\
Parahippocampal & 0.123 & 0.866 & 0.118 & 0.867 & \textbf{0.114} & \textbf{0.874} \\
Fusiform & 0.115 & 0.876 & 0.112 & 0.878 & \textbf{0.105} & \textbf{0.893} \\
Inferior temporal & 0.111 & 0.873 & 0.107 & 0.885 & \textbf{0.103} & \textbf{0.888} \\
Posterior cingulate & 0.121 & 0.849 & 0.113 & 0.858 & \textbf{0.112} & \textbf{0.861} \\
\bottomrule
\end{tabular*}
\end{table}

\subsubsection{Qualitative results}
\label{subsubsec:qualitative_results}

Figure~\ref{fig:slow_progression} and Figure~\ref{fig:fast_progression} show representative examples with slow and fast tau progression. In the slow-progression example, the measured follow-up surface showed mild localized increases in temporal uptake over 5.45 years. The zoomed-in regions and error maps in Figure~\ref{fig:slow_progression} show that pvDiT reproduced these localized changes, whereas both Transformer regression and linear regression remained closer to the baseline surface and underestimated the localized progression, as indicated by the larger and darker blue regions of underestimation in the error maps. In the fast-progression example, pvDiT captured the marked increase in temporal tau burden over 1.48 years and more closely matched the spatial extent and intensity of the measured follow-up. In the zoomed-in regions of Figure~\ref{fig:fast_progression}, Transformer regression produced a visually stronger increase than the ground truth at follow-up, whereas linear regression predicted insufficient progression and underestimated both its intensity and spatial extent as reflected by the extensive blue regions in its error map.

\begin{figure}[t]
\centering
\includegraphics[width=0.94\linewidth]{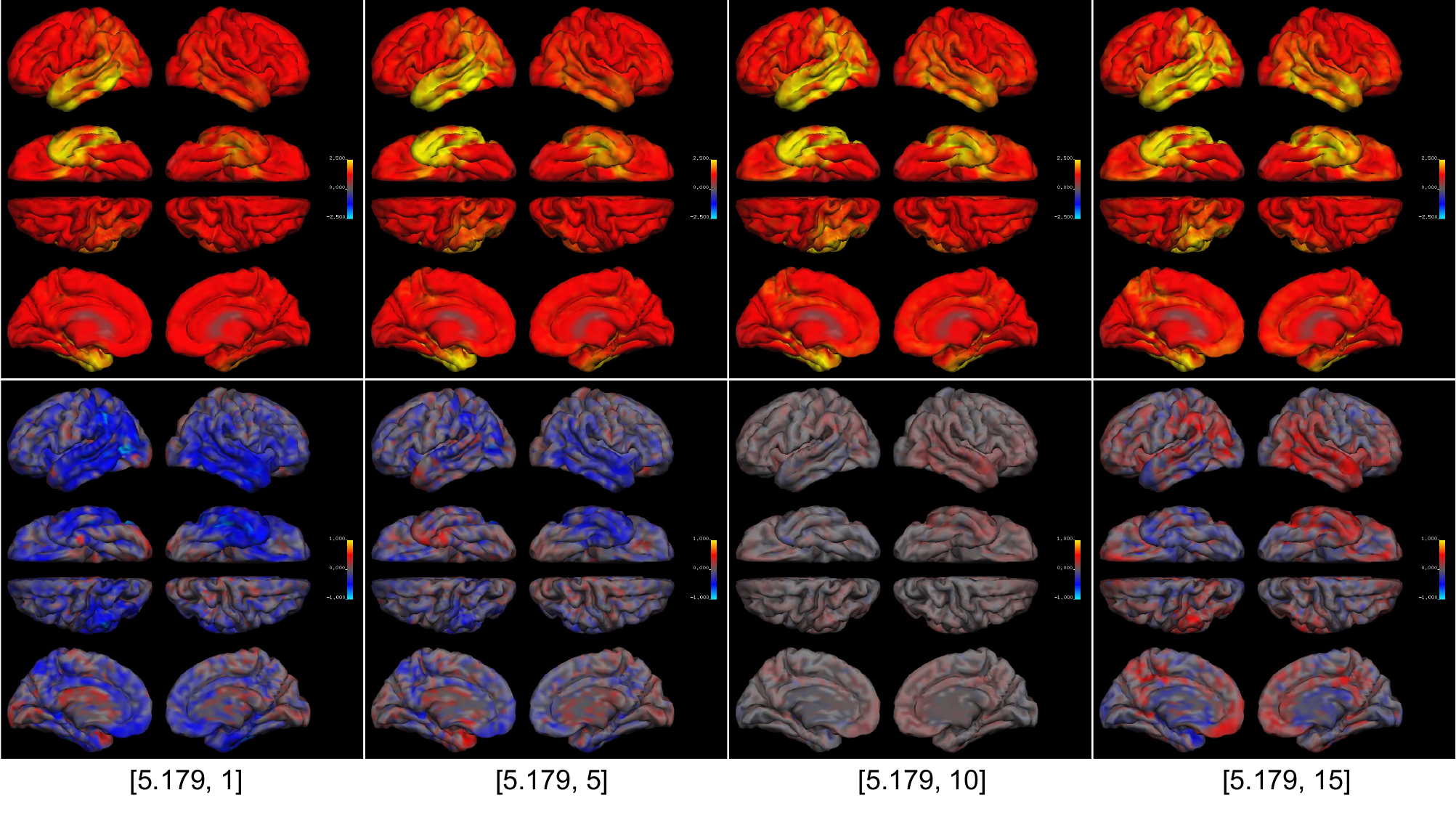}
\caption{Sensitivity of pvDiT predictions to follow-up p-tau217. Baseline p-tau217 is fixed at 5.179 while follow-up p-tau217 is varied over 1, 5, 10, and 15. The upper row shows the predicted follow-up tau PET surfaces, and the lower row shows the corresponding difference maps relative to the prediction obtained using the original plasma pair [5.179, 9.024]. The baseline tau PET surface and scan interval are fixed across all conditions.}
\label{fig:followup_plasma_sensitivity}
\end{figure}

\subsection{Ablation study}
\label{subsec:ablation}

\subsubsection{Plasma-conditioning ablation}
\label{subsubsec:plasma_ablation}

Table~\ref{tab:ablation} summarizes the effects of plasma p-tau217 conditioning on the performance of pvDiT. Adding follow-up p-tau217 to the model without any plasma conditioning reduced whole-cortex NRMSE from 0.125 to 0.122 and increased SSIM from 0.868 to 0.875. Adding baseline p-tau217 to the follow-up condition further reduced whole-cortex NRMSE to 0.118 and increased SSIM to 0.881. Relative to follow-up plasma alone, the complete conditioning design reduced whole-cortex NRMSE by 3.3\% and improved both metrics in every evaluated region. Relative to the model without plasma, it
reduced whole-cortex NRMSE by 5.6\% and increased SSIM by 0.013. These results show that follow-up p-tau217 was informative and that baseline p-tau217 provided additional information for longitudinal prediction.

\Needspace{8\baselineskip}
\subsubsection{Sensitivity to plasma conditions}
\label{subsubsec:plasma_sensitivity}

To further characterize the sensitivity of pvDiT to the plasma conditions, we varied baseline and follow-up p-tau217 separately while holding the baseline tau PET surface, scan interval, and the other plasma condition fixed. For a representative subject, the original baseline and follow-up plasma p-tau217 values were 5.179 and 9.024, respectively. To visualize the spatial effects of varying each plasma measurement, we generated difference maps by subtracting the predicted follow-up surface obtained with the original plasma measurements from those obtained with the modified measurements.

Figure~\ref{fig:baseline_plasma_sensitivity} shows the effect of varying baseline p-tau217 while fixing the follow-up value at 9.024. Decreasing baseline p-tau217 below the original value of 5.179 resulted in higher predicted SUVRs, with the most pronounced increases observed in the temporal cortex. Conversely, increasing baseline p-tau217 resulted in lower predicted SUVRs in similar cortical regions. These observations suggest that, for a fixed follow-up p-tau217 value, a larger longitudinal increase in plasma p-tau217 was associated with greater predicted cortical tau accumulation.

Figure~\ref{fig:followup_plasma_sensitivity} shows the effect of varying follow-up plasma p-tau217 while fixing the baseline value at 5.179. Decreasing follow-up p-tau217 below the original value of 9.024 resulted in substantially lower predicted SUVRs across widespread cortical regions. Conversely, increasing follow-up p-tau217 resulted in higher predicted SUVRs, with the most pronounced increases in both magnitude and spatial extent observed in the temporal cortex. Within the evaluated ranges, variations in follow-up p-tau217 produced more pronounced changes in the predicted tau PET surfaces than variations in baseline p-tau217. Taken together, these results suggest that pvDiT is sensitive to both baseline and follow-up p-tau217 measures and that greater longitudinal increases in plasma p-tau217 are associated with greater predicted cortical tau accumulation in this representative subject.

\section{Discussion}
\label{sec:discussion}

This study proposes a plasma-guided vertex-wise diffusion Transformer, pvDiT, that synthesizes follow-up tau PET cortical surfaces for the same subject by leveraging the individual spatial distribution provided by baseline tau PET and the longitudinal disease information reflected by baseline and follow-up plasma p-tau217 measurements. pvDiT achieved the lowest NRMSE across the whole cortex and all five AD-related regions, while also attaining higher SSIM values in four regions closely associated with early- to intermediate-stage tau propagation: the entorhinal cortex, parahippocampal gyrus, fusiform gyrus, and inferior temporal gyrus. Qualitative results further demonstrated that, compared with the baseline models, the proposed model can better predict the cortical distribution of follow-up tau burden in both slowly and rapidly progressing cases. Ablation experiments further confirmed that both baseline and follow-up p-tau217 provide useful information for prediction. When repeated PET scans are difficult to obtain, this approach offers a promising technical framework to support disease progression assessment and data augmentation for deep learning applications.

An interesting finding of this study is that baseline plasma p-tau217 provided additional information for follow-up tau PET synthesis even when baseline tau PET imaging was already available. Specifically, incorporating baseline plasma p-tau217 in addition to follow-up plasma p-tau217 reduced NRMSE and increased SSIM across all five evaluated cortical regions. One possible explanation is that subjects with similar follow-up plasma p-tau217 levels may have experienced different degrees of plasma p-tau217 elevation over time. Incorporating both baseline and follow-up measures allows the model to capture information regarding longitudinal changes in plasma p-tau217 in addition to its absolute level at follow-up. This interpretation is further supported by the sensitivity analysis, in which decreasing baseline p-tau217 or increasing follow-up p-tau217 resulted in greater predicted cortical tau accumulation in the representative subject.

Several limitations exist for this study. First, discrepancies remain between the synthesized and measured tau PET surfaces. Therefore, the synthesized surfaces should not be considered substitutes for acquired tau PET images in clinical practice. Second, the current study included a relatively small cohort of 113 participants with 210 longitudinal scan pairs. Future work will focus on expanding the longitudinal dataset and validating the proposed framework in independent cohorts to assess its robustness and generalizability. We will also investigate the incorporation of structural connectivity derived from diffusion tensor imaging (DTI) to provide additional information regarding potential pathways of tau propagation~\citep{jacobs2018structural}. Furthermore, additional conditioning variables associated with AD progression, including amyloid burden quantified on the Centiloid scale~\citep{https://doi.org/10.1016/j.jalz.2014.07.003}, age, sex~\citep{smith2020accumulation}, and cognitive test scores~\citep{pontecorvo2017relationships}, will be explored to enable a more comprehensive characterization of individual disease states and potentially improve the accuracy of longitudinal tau PET synthesis.

\section{Conclusion}
\label{sec:conclusion}

In this work, we developed a plasma-guided vertex-level diffusion Transformer to synthesize follow-up cortical tau PET maps by integrating baseline tau PET imaging with longitudinal plasma p-tau217 measures. Evaluations on the ADNI cohort demonstrated that pvDiT achieved greater accuracy in estimating whole-cortex and regional tau burden than both Transformer-based regression and linear regression. Incorporating both baseline and follow-up plasma p-tau217 measurements further improved quantitative accuracy compared with using follow-up plasma p-tau217 alone. These findings highlight the potential of integrating longitudinal plasma biomarkers with baseline tau PET imaging to characterize regional changes in cortical tau burden and augment longitudinal neuroimaging datasets when follow-up PET scans are unavailable.

\section*{Acknowledgments}
This work was supported by NIH grants R01EB034692 and R01AG078250. Data used in preparation of this article were obtained from the Alzheimer's Disease Neuroimaging Initiative (ADNI) database (\url{https://adni.loni.usc.edu}). As such, the investigators within the ADNI contributed to the design and implementation of ADNI and/or provided data but did not participate in analysis or writing of this report. A complete listing of ADNI investigators can be found at: \url{https://adni.loni.usc.edu/wp-content/uploads/how_to_apply/ADNI_Acknowledgement_List.pdf}. Data collection and sharing for the Alzheimer's Disease Neuroimaging Initiative (ADNI) is funded by the National Institute on Aging (National Institutes of Health Grant U19AG024904). The grantee organization is the Northern California Institute for Research and Education. In the past, ADNI has also received funding from the National Institute of Biomedical Imaging and Bioengineering, the Canadian Institutes of Health Research, and private sector contributions through the Foundation for the National Institutes of
Health (FNIH) including generous contributions from the following: AbbVie, Alzheimer's Association; Alzheimer's Drug Discovery Foundation; Araclon Biotech; BioClinica, Inc.; Biogen; Bristol-Myers Squibb Company; CereSpir, Inc.; Cogstate; Eisai Inc.; Elan Pharmaceuticals, Inc.; Eli Lilly and Company; EuroImmun; F. Hoffmann-La Roche Ltd and its affiliated company Genentech, Inc.; Fujirebio; GE Healthcare; IXICO Ltd.; Janssen Alzheimer Immunotherapy Research \& Development, LLC.; Johnson \& Johnson Pharmaceutical Research \& Development LLC.; Lumosity; Lundbeck; Merck \& Co., Inc.; Meso Scale Diagnostics, LLC.; NeuroRx Research; Neurotrack Technologies; Novartis Pharmaceuticals Corporation; Pfizer Inc.; Piramal Imaging; Servier; Takeda Pharmaceutical Company; and Transition Therapeutics. The study is coordinated by the Alzheimer's Therapeutic Research Institute at the University of Southern California, and ADNI data are disseminated by the Laboratory for Neuro Imaging at the University of Southern California.

\begingroup
\small
\bibliographystyle{abbrvnat}
\bibliography{pvdit_refs}
\endgroup

\end{document}